\documentclass[conference]{IEEEtran}
\usepackage{amsmath,amssymb,amsfonts}
\usepackage{graphicx}
\usepackage{booktabs}
\usepackage{cite}
\usepackage{xcolor}
\usepackage{comment}
\usepackage[colorlinks=true,citecolor=black,linkcolor=black,urlcolor=black]{hyperref}
\graphicspath{{output/pdf/}}

\definecolor{prabhatblue}{rgb}{0.05,0.25,0.95}
\definecolor{Marcosgreen}{rgb}{0.0,0.6,0.15}

\newcommand{\bh}{\mathbf{h}}
\newcommand{\bp}{\mathbf{p}}
\newcommand{\bq}{\mathbf{q}}
\newcommand{\bv}{\mathbf{v}}
\newcommand{\bJ}{\mathbf{J}}
\newcommand{\bR}{\mathbf{R}}
\newcommand{\bI}{\mathbf{I}}
\newcommand{\bQ}{\mathbf{Q}}
\newcommand{\bU}{\mathbf{U}}
\newcommand{\bg}{\mathbf{g}}
\newcommand{\bSig}{\boldsymbol{\Sigma}}
\newcommand{\Pperp}{\mathbf{P}_{b}^{\perp}}

\begin{document}

\title{{\fontsize{20}{23}\selectfont
Predictive-Covariance Artificial Noise for Near-Field\\
Physical-Layer Security under Tracking Uncertainty}}

\author{%
\IEEEauthorblockN{Marcos~Collares~Bina\IEEEauthorrefmark{1},
Prabhat Gupta\IEEEauthorrefmark{1},
Rui~Dinis\IEEEauthorrefmark{2}, and
Marco~Gomes\IEEEauthorrefmark{1}}
\IEEEauthorblockA{\IEEEauthorrefmark{1}Instituto de Telecomunica\c{c}\~oes and
Department of Electrical and Computer Engineering,\\
University of Coimbra, Coimbra, Portugal}
\IEEEauthorblockA{\IEEEauthorrefmark{2}Instituto de Telecomunica\c{c}\~oes and
Faculty of Science and Technology,\\
Universidade Nova de Lisboa, Caparica, Portugal}
}

\maketitle

\begin{abstract}
Near-field beam focusing can separate co-angular terminals by range, but the resulting security null can be much narrower transversely than radially. An eavesdropper whose predicted position carries tracking uncertainty may therefore leave a point null under modest transverse error, even when the predicted range remains accurate. This paper maps the tracker-reported
position and covariance into an uncentered predictive channel second-moment matrix and places artificial noise (AN) on its dominant spatial modes inside the legitimate receiver's nullspace. A second-order spherical-wave expansion yields a closed-form local approximation. For larger uncertainty, a Gauss--Hermite quadrature rule provides a positive-semidefinite fallback. Numerical results show that tracking-error orientation strongly affects leakage. At equal AN power, isotropic nullspace AN remains weak, whereas predictive shaping substantially lowers the eavesdropper mean signal-to-interference-plus-noise ratio (SINR). A tracker-in-the-loop example shows that the placement advantage persists under periodic redesign.
\end{abstract}


\section{Introduction}
\label{sec:intro}

Extremely large antenna arrays (ELAAs) operate over apertures large enough
that terminals may lie within the radiative near field, where spherical
wavefronts make the channel response depend on both angle and range.  This
enables joint angle--range focusing, so terminals at similar angles but
different distances can be spatially resolved \cite{ref_cui,ref_tutorial}.

For physical-layer security (PLS), this range dependence provides an
additional means of separating a legitimate receiver from an eavesdropper. Even when both lie along similar angular directions, they need not experience the same array response \cite{ref_nfpls,ref_zhao_twc}.  This property has motivated several secure near-field beamforming designs that exploit joint angle--range discrimination to suppress information leakage
\cite{ref_zhangtcom,ref_eldar,ref_tang}.  At the same time, the resulting spatial selectivity makes security dependent on localization accuracy.  In
particular, the suppression region around a predicted eavesdropper position
can be much narrower transversely than radially, so a modest transverse error may move the eavesdropper outside the null even when its predicted range remains nearly correct.  This motivates protecting not only a predicted point, but also the region in which the eavesdropper may actually lie.

Artificial noise (AN) provides a natural mechanism for this purpose.
Conventional AN occupies the nullspace of the legitimate channel, preserving
the intended signal while jamming other directions \cite{ref_goel}.
Near-field studies have shown that this strategy can secure otherwise
vulnerable co-angular links \cite{ref_zhangtcom,ref_tang}.  Information and
AN designs for MIMO wiretap channels under imperfect channel state
information (CSI) have also been studied \cite{ref_mukherjee}.  Other robust
near-field formulations protect a prescribed, deterministic uncertainty
region, as in secure integrated sensing and communications (ISAC) systems
\cite{ref_isac}.  Array-processing methods likewise control the response over
a neighborhood, using derivative constraints, covariance tapers,
motion-robust beamforming \cite{ref_er,ref_guerci,ref_gershman}, or curved
caustic beams \cite{ref_caustic}.

A mobile eavesdropper leads to a different uncertainty model.  Rather than a
prescribed region fixed at design time, a tracker supplies a predicted
position and a time-varying error covariance.  Range and angle information in
the near field allows terminals to be localized and tracked
\cite{ref_tutorial}.  In \cite{ref_uav}, a ground base station tracks an
eavesdropping unmanned aerial vehicle from near-field echo measurements with
an extended Kalman filter (EKF) and designs its information and AN
beamformers for the predicted position.  The EKF error covariance enters the
design only as a trace constraint.  In \cite{ref_mobility}, a base station
tracks a mobile eavesdropper from ISAC echoes with an EKF and bounds the
channel uncertainty using the predicted angle and range variances.  The
remaining design problem is how the tracker reported position covariance should be mapped through the spherical-wave channel to determine where the AN is placed. 

The covariance matters through its orientation as well as its size.  The
radial--transverse asymmetry that makes the point null fragile also means
that Cartesian position errors perturb the spherical-wave channel unevenly,
and correlation between them rotates the uncertainty ellipse.  Using only the
predicted position therefore discards information the tracker already
provides, whereas treating all nearby positions alike ignores the geometry of
the channel.

We address this by mapping the predicted position and its full 2-D
covariance into a predictive channel second-moment matrix, whose dominant
modes shape AN within the legitimate receiver's nullspace.  The resulting AN
footprint adapts not only to the predicted position but also to the
magnitude, orientation, and correlation of the tracking uncertainty.  The
main contributions are:
\begin{itemize}
\setlength{\itemsep}{0pt}
\setlength{\parskip}{0pt}
\item a closed-form approximation of the predictive uncentered channel
second-moment matrix from a second-order spherical-wave expansion,
explicitly weighted by the tracker covariance of the eavesdropper;

\item a positive-semidefinite quadrature fallback outside the
local-approximation regime, with a numerical check of where it is needed;

\item a low-rank predictive-subspace AN design in the legitimate nullspace,
with a dimensional explanation for the limited efficiency of isotropic
nullspace AN; and

\item a characterization of how radial, transverse, and correlated tracking
errors shape the AN power allocation and spatial footprint, illustrated with
a compact periodic-redesign mobility example.
\end{itemize}

Section~\ref{sec:model} introduces the system and tracking model,
Section~\ref{sec:secondmoment} derives the predictive channel second moment,
Section~\ref{sec:pcan} presents the proposed AN design,
Section~\ref{sec:results} provides the numerical results, and
Section~\ref{sec:conclusion} concludes the paper.

\textit{Notation}: Bold lowercase and uppercase letters denote vectors and
matrices; $(\cdot)^T$, $(\cdot)^H$, $\|\cdot\|$, $\operatorname{tr}(\cdot)$,
and $\mathbb{E}[\cdot]$ denote the transpose, Hermitian transpose, Euclidean
norm, trace, and expectation; $\bI$ is the identity matrix,
$\bQ\succeq\mathbf{0}$ denotes a positive-semidefinite $\bQ$, and
$[x]^{+}=\max(x,0)$.  $\mathcal{CN}(\mathbf{0},\mathbf{C})$ and
$\mathcal{N}(\mathbf{0},\mathbf{C})$ denote circularly symmetric complex and
real Gaussian distributions with covariance $\mathbf{C}$, respectively.

\section{System and Tracking Model}
\label{sec:model}

\subsection{Array and Terminals}
\label{sec:scenario}

\begin{figure}[t]
\centering
\includegraphics[width=0.93\columnwidth]{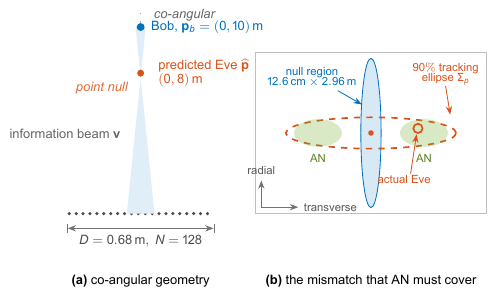}
\caption{Co-angular near-field geometry and the anisotropy motivating the
design.  The information beam places a null at the predicted eavesdropper
position, but the null is much narrower transversely than radially.  When the
tracking uncertainty is predominantly transverse, predictive-covariance AN
concentrates power along the directions in which Eve is most likely to leave
the point null.}
\label{fig:model}
\end{figure}

A transmitter equipped with an $N$-element half-wavelength uniform linear
array (ULA) of aperture $D$, placed along the $x$-axis and centered at the
origin, sends a confidential message to a single-antenna legitimate receiver
(Bob) in the presence of a single-antenna eavesdropper (Eve).  Both terminals
lie in the radiative near field of the array, which therefore operates as an
ELAA.  The analysis is carried out in a plane, where element
$n\in\{1,\ldots,N\}$ is at the known position $\bq_n\in\mathbb{R}^{2}$.  A
generic location is denoted by $\bp\in\mathbb{R}^{2}$, while Bob and Eve are
at $\bp_b,\bp_e\in\mathbb{R}^{2}$, respectively.  Bob's position is known,
whereas knowledge of $\bp_e$ depends on the localization scenario below.
Transmission is narrowband at carrier wavelength $\lambda$.
Fig.~\ref{fig:model} illustrates the co-angular geometry considered
throughout, in which Bob and the predicted position of Eve lie along the same
direction from the array center but at different ranges.

\subsection{Near-Field Channel and Tracking Interface}
\label{sec:channel}

In the radiative near field, the plane-wave approximation is replaced by a
spherical-wave channel model.  With
$d_n(\bp)=\|\bp-\bq_n\|$ the distance from element $n$ to a generic location
$\bp$, the narrowband line-of-sight (LoS) channel
$\bh(\bp)\in\mathbb{C}^{N}$ has entries
\begin{equation}
[\bh(\bp)]_n=
\frac{\lambda}{4\pi d_n(\bp)}
e^{-\jmath 2\pi d_n(\bp)/\lambda},
\label{eq:channel}
\end{equation}
so Bob's channel is $\bh_b=\bh(\bp_b)$.

When tracking uncertainty is considered, the transmitter receives from a
Kalman-family tracker, at scheduling instant $t$, a prediction
$\widehat{\bp}_e[t+\tau|t]$ of Eve's position at the future instant $t+\tau$,
where $\tau$ is the prediction horizon, together with the covariance of the
prediction error $\mathbf{e}=\bp_e-\widehat{\bp}_e\in\mathbb{R}^{2}$ given the
measurements up to $t$,
\begin{equation}
\bSig_p[t+\tau|t]=\mathbb{E}\!\left[\mathbf{e}\mathbf{e}^T\right].
\label{eq:tracker}
\end{equation}
Omitting time indices hereafter, $\mathbf{e}\sim\mathcal{N}(\mathbf{0},\bSig_p)$
with $\bSig_p\succeq\mathbf{0}$, so that $\bp_e=\widehat{\bp}_e+\mathbf{e}$.
The eigenvectors and eigenvalues of $\bSig_p$ give the orientation and
variances of the uncertainty ellipse, while its off-diagonal entries capture
correlated Cartesian errors and rotation of the ellipse along the predicted
trajectory.

The actual Eve channel is $\bh(\bp_e)$, whereas
$\bh_e=\bh(\widehat{\bp}_e)$ is the predicted channel used for the design.
The formulation requires only $\widehat{\bp}_e$ and $\bSig_p$, independently
of the tracker's internal state-transition and measurement models.  Exact
position knowledge is recovered as the deterministic case
$\widehat{\bp}_e=\bp_e$ and $\bSig_p=\mathbf{0}$.  For brevity, from
Section~\ref{sec:secondmoment} onward we write $\bp$ and $\widehat{\bp}$ for
Eve's true and predicted positions, respectively.

\subsection{Bob-Nullspace AN and Point-Null Precoder}
\label{sec:design}

The AN is confined to the nullspace of Bob's channel so that it does not
interfere with him.  Define the orthogonal projector onto that nullspace,
\begin{equation}
\Pperp=\bI-\frac{\bh_b\bh_b^H}{\|\bh_b\|^2}.
\label{eq:bobprojector}
\end{equation}
For any candidate matrix
$\widetilde{\bQ}\in\mathbb{C}^{N\times N}$, $\widetilde{\bQ}\succeq\mathbf{0}$,
describing the desired AN placement, the AN covariance is the projected and
normalized matrix
\begin{equation}
\bQ=
\frac{\Pperp\widetilde{\bQ}\Pperp}
{\operatorname{tr}\!\left(\Pperp\widetilde{\bQ}\Pperp\right)},
\label{eq:bobcovariance}
\end{equation}
which is positive semidefinite and has unit trace.  Since $\Pperp\bh_b=\mathbf{0}$, $\bh_b^H\bQ\bh_b=0$, and the AN schemes
considered below differ only in how the AN covariance is spatially shaped.
The isotropic scheme is recovered with $\widetilde{\bQ}=\bI$, whereas the
proposed design uses the predictive second moment derived in
Section~\ref{sec:secondmoment}, as detailed in Section~\ref{sec:pcan}.

To isolate the effect of AN placement, the information beam is fixed across
all schemes as the point-null precoder
\begin{equation}
\bv=
\frac{
\left(\bI-\bh_e\bh_e^H/\|\bh_e\|^2\right)\bh_b
}{
\left\|
\left(\bI-\bh_e\bh_e^H/\|\bh_e\|^2\right)\bh_b
\right\|
},
\label{eq:pointprecoder}
\end{equation}
which focuses on Bob while satisfying $\bh_e^H\bv=0$.  Under exact position
knowledge the null is centered at Eve; under tracking uncertainty it is
centered at $\widehat{\bp}_e$, while Eve experiences the actual channel
$\bh(\bp_e)$.

\subsection{Signal Model and Security Metrics}
\label{sec:metrics}

Let $s$ be the confidential data symbol, with $\mathbb{E}[|s|^2]=1$, and let
$\mathbf{z}\sim\mathcal{CN}(\mathbf{0},\bQ)$ be the AN vector, independent of
$s$.  For total power $P_T$ and AN fraction $\rho\in[0,1)$, the transmitted
vector $\mathbf{x}\in\mathbb{C}^{N}$ is
\begin{equation}
\mathbf{x}=
\sqrt{(1-\rho)P_T}\,\bv s
+\sqrt{\rho P_T}\,\mathbf{z}.
\label{eq:txsignal}
\end{equation}
Since $\|\bv\|=1$ and $\operatorname{tr}(\bQ)=1$, $(1-\rho)P_T$ and
$\rho P_T$ are the information and AN powers, respectively.

Bob and Eve receive
$y_b=\bh_b^H\mathbf{x}+n_b$ and
$y_e=\bh^H(\bp_e)\mathbf{x}+n_e$, respectively, where
$n_b,n_e\sim\mathcal{CN}(0,\sigma_n^2)$ denote additive white Gaussian noise
samples.  Eve's SINR is
\begin{equation}
\gamma_e(\bp_e)=
\frac{(1-\rho)P_T|\bh^H(\bp_e)\bv|^2}
{\sigma_n^2+\rho P_T\bh^H(\bp_e)\bQ\bh(\bp_e)}.
\label{eq:sinr}
\end{equation}
Since the AN is nulled at Bob, his SNR is
\begin{equation}
\gamma_b=
\frac{(1-\rho)P_T|\bh_b^H\bv|^2}{\sigma_n^2}.
\label{eq:sinrbob}
\end{equation}
The instantaneous secrecy rate is
\begin{equation}
R_s(\bp_e)=
\left[
\log_2(1+\gamma_b)
-\log_2\bigl(1+\gamma_e(\bp_e)\bigr)
\right]^+,
\label{eq:secrecy}
\end{equation}
and its average over the tracking error,
$\bar R_s=\mathbb{E}_{\mathbf{e}}
[R_s(\widehat{\bp}_e+\mathbf{e})]$, is the end-to-end security metric.
All AN schemes below share $\rho$ and $\bv$, hence Bob's SNR is identical
across them.

\subsection{Near-Field Anisotropy}
\label{sec:aniso}

For aperture $D=(N-1)\lambda/2$ and range $r$, the array response
decorrelates over approximately $\lambda r/D$ transversely (perpendicular to
the line of sight) and $2\lambda(r/D)^2$ radially (along it), a ratio of
$2r/D$.  At 28 GHz, a 128-element half-wavelength ULA has $D=0.680$ m, so at
$r=8$ m these scales are 12.6 cm and 2.96 m, respectively, yielding a ratio
of 23.5.  The null that \eqref{eq:pointprecoder} places at $\widehat{\bp}_e$
is therefore narrow transversely and elongated along range.  A
centimeter-scale transverse displacement can leave a point null even when a
much larger radial displacement remains inside it, so leakage depends on both
the magnitude and orientation of the tracking error.

\section{Predictive Spherical-Wave Second Moment}
\label{sec:secondmoment}

The AN design requires characterizing Eve's channel over the predicted
uncertainty region.  For any beam $\mathbf{b}$, the average delivered power is
$\mathbb{E}[|\bh^H(\bp)\mathbf{b}|^2]
=\mathbf{b}^H\overline{\bR}\mathbf{b}$, where
\begin{equation}
\overline{\bR}\triangleq
\mathbb{E}_{\mathbf{e}}\!\left[
\bh(\widehat{\bp}+\mathbf{e})
\bh^H(\widehat{\bp}+\mathbf{e})\right],
\qquad
\mathbf{e}\sim\mathcal{N}(\mathbf{0},\bSig_p),
\label{eq:target}
\end{equation}
is the uncentered channel second moment.  As the prediction becomes exact,
$\overline{\bR}\rightarrow\bh_e\bh_e^H$, rather than zero.
Hereafter, predictive covariance refers to the position covariance
$\bSig_p$, whereas $\overline{\bR}$ denotes the corresponding channel second
moment.  We evaluate \eqref{eq:target} using either a local closed-form
approximation or deterministic quadrature.

Define $\bh_0=\bh(\widehat{\bp})=\bh_e$,
$\bh_i=\partial\bh/\partial p_i$, and
$\bh_{ij}=\partial^2\bh/\partial p_i\partial p_j$, all evaluated at
$\widehat{\bp}$, and let $\bJ=[\bh_1,\bh_2]$.  With $k=2\pi/\lambda$,
$d_n=d_n(\widehat{\bp})$, $\alpha_n=d_n^{-1}+\jmath k$, and
$s_{n,i}=(\widehat{p}_i-q_{n,i})/d_n$ the $i$th direction cosine from
element $n$ to $\widehat{\bp}$,
\begin{equation}
[\bh_i]_n=-[\bh]_n\,\alpha_n s_{n,i},
\label{eq:firstderivative}
\end{equation}
\begin{equation}
[\bh_{ij}]_n=[\bh]_n\left[
\left(\alpha_n^2+d_n^{-2}\right)s_{n,i}s_{n,j}
-\frac{\alpha_n}{d_n}
\left(\delta_{ij}-s_{n,i}s_{n,j}\right)\right].
\label{eq:secondderivative}
\end{equation}

Using the second-order spherical-wave expansion
\begin{equation}
\bh(\widehat{\bp}+\mathbf{e})\approx
\bh_0+\bJ\mathbf{e}
+\frac{1}{2}\sum_{i,j}\bh_{ij}e_i e_j
\label{eq:taylor}
\end{equation}
in \eqref{eq:target} and retaining terms through first order in $\bSig_p$
gives
\begin{equation}
\overline{\bR}_{\mathrm{T}}=
\bh_0\bh_0^H+\bJ\bSig_p\bJ^H
+\frac{1}{2}\left(\bh_0\bg^H+\bg\bh_0^H\right),
\label{eq:rbar}
\end{equation}
where
\begin{equation}
\bg=\sum_{i,j}[\bSig_p]_{ij}\bh_{ij}.
\label{eq:gvec}
\end{equation}
The linear term vanishes because $\mathbb{E}[\mathbf{e}]=\mathbf{0}$, while
the linear--quadratic cross terms vanish because the third moments of a
zero-mean Gaussian are zero.  The discarded remainder is
$O(\|\bSig_p\|^2)$.  Equation~\eqref{eq:rbar} preserves the orientation of
the tracking covariance, and
\[
\operatorname{range}(\overline{\bR}_{\mathrm{T}})
\subseteq
\operatorname{range}\!\left([\bh_0,\bh_1,\bh_2,\bg]\right),
\]
so $\operatorname{rank}(\overline{\bR}_{\mathrm{T}})\le4$.

The cross term
$\frac{1}{2}(\bh_0\bg^H+\bg\bh_0^H)$ is not necessarily positive
semidefinite, so the truncated approximation may become indefinite as the
uncertainty grows.  Rather than clipping materially negative eigenvalues,
we then use product Gauss--Hermite quadrature.  Let $\mathbf{L}$ satisfy
$\bSig_p=\mathbf{L}\mathbf{L}^T$.  The substitution
$\mathbf{e}=\sqrt{2}\mathbf{L}\boldsymbol{\xi}$ reduces the Gaussian weight
in \eqref{eq:target} to $e^{-\|\boldsymbol{\xi}\|^2}$.  Thus, for
$N_{\mathrm{GH}}$ one-dimensional Hermite nodes and weights
$(\xi_q,w_q)$ associated with the weight $e^{-\xi^2}$,
\begin{equation}
\overline{\bR}_{\mathrm{GH}}
=
\frac{1}{\pi}
\sum_{q,\ell=1}^{N_{\mathrm{GH}}}
w_qw_\ell\,
\bh(\widehat{\bp}+\mathbf{e}_{q\ell})
\bh^H(\widehat{\bp}+\mathbf{e}_{q\ell}),
\label{eq:gh}
\end{equation}
where
$\mathbf{e}_{q\ell}=\sqrt{2}\mathbf{L}[\xi_q,\xi_\ell]^T$.
This construction is positive semidefinite and requires
$N_{\mathrm{GH}}^2$ channel evaluations.

Let $\sigma_{\max}^2$ be the largest eigenvalue of $\bSig_p$.  We use
\eqref{eq:rbar} for $\sigma_{\max}\le2\lambda$ and
\eqref{eq:gh} with $N_{\mathrm{GH}}=9$ otherwise.  This is a
geometry-dependent numerical switching rule, validated in
Section~\ref{sec:results}, rather than a universal threshold.  Here,
$2\lambda=21.4$ mm, approximately one sixth of the transverse focal-spot
scale.

\section{Predictive-Covariance AN}
\label{sec:pcan}

The usual isotropic nullspace AN covariance is
\begin{equation}
\bQ_{\mathrm{iso}}=\frac{\Pperp}{\operatorname{tr}(\Pperp)}.
\label{eq:qiso}
\end{equation}
Since Bob has a single antenna, $\operatorname{tr}(\Pperp)=N-1$ and only
$1/(N-1)$ of the AN variance is assigned to each orthogonal nullspace mode,
whereas, under the local Taylor model, Eve's predictive channel second moment
occupies at most four modes by \eqref{eq:rbar}.  Filling the entire nullspace
therefore spreads AN power across directions unrelated to the predictive
second moment, and this dilution worsens as the array grows.

The design places the AN in the spatial modes where Eve's channel is
predicted to have energy, while keeping it invisible to Bob.  Both
requirements are met by projecting the predictive second moment
\eqref{eq:target} onto Bob's nullspace,
\begin{equation}
\widetilde{\bR}=\Pperp\overline{\bR}\Pperp
=\bU\operatorname{diag}(\mu_1,\ldots,\mu_N)\bU^H,
\quad \mu_1\ge\cdots\ge\mu_N,
\end{equation}
where the columns $\mathbf{u}_i$ of $\bU$ are the candidate AN directions and
$\mu_i$ is the mean AN power that each would deliver to Eve.  Writing
$\mu_i^+=\max(\mu_i,0)$, so that small negative eigenvalues are set to zero,
retain the smallest $r_{\mathrm{AN}}$ satisfying
\begin{equation}
\frac{\sum_{i=1}^{r_{\mathrm{AN}}}\mu_i^+}{\sum_{i=1}^{N}\mu_i^+}
\ge\eta,\qquad \eta=0.999,
\end{equation}
and form
\begin{equation}
\bQ_{\mathrm{PC}}=\bU_{r_{\mathrm{AN}}}
\operatorname{diag}\!\left(
\frac{\mu_1^+}{\sum_{j\le r_{\mathrm{AN}}}\mu_j^+},\ldots,
\frac{\mu_{r_{\mathrm{AN}}}^+}{\sum_{j\le r_{\mathrm{AN}}}\mu_j^+}
\right)\bU_{r_{\mathrm{AN}}}^H.
\label{eq:qpc}
\end{equation}
By construction $\bQ_{\mathrm{PC}}\succeq\mathbf{0}$,
$\operatorname{tr}(\bQ_{\mathrm{PC}})=1$, and
$\bh_b^H\bQ_{\mathrm{PC}}\bh_b=0$, so it is already of the form
\eqref{eq:bobcovariance} and no further projection is needed.  Concentrating
all AN power along $\mathbf{u}_1$, the dominant eigenvector of
$\widetilde{\bR}$, maximizes the mean received AN power associated with the
predictive second moment.  The eigenvalue-weighted construction in
\eqref{eq:qpc} instead covers the retained predictive subspace with a
low-rank covariance, rather than concentrating all AN power in a single mode;
it is not claimed to minimize the nonlinear average Eve SINR in
\eqref{eq:sinr}.

For $K$ tracked eavesdroppers, replace $\overline{\bR}$ by
$\sum_k\omega_k\overline{\bR}_k$, with $\omega_k\ge0$ and
$\sum_k\omega_k=1$, before projection.  The method avoids semidefinite
optimization and requires only projection and eigendecomposition of the
predictive second-moment matrix.

\section{Numerical Results}
\label{sec:results}

\subsection{Reproducible Setup}

The main simulation parameters are summarized in
Table~\ref{tab:params}.

\begin{table}[t]
\centering
\caption{Main simulation parameters.}
\label{tab:params}
\footnotesize
\setlength{\tabcolsep}{2.8pt}
\renewcommand{\arraystretch}{1.05}
\begin{tabular}{@{}llll@{}}
\toprule
Parameter & Value & Parameter & Value \\
\midrule
Carrier frequency $f_c$ & 28 GHz
& Array elements $N$ & 128 \\

Wavelength $\lambda$ & 10.7 mm
& Element spacing & $\lambda/2$ \\

Aperture $D$ & 0.680 m
& Rayleigh distance & 86.4 m \\

Bob position $\bp_b$ & $(0,10)$ m
& Predicted Eve $\widehat{\bp}$ & $(0,8)$ m \\

Major-axis std. $\sigma_{\max}$
& 5--50 mm
& Minor-axis std. & $\sigma_{\max}/5$ \\

Reference MRT SNR & 20 dB
& AN fraction $\rho$ & 0.3 \\

Retention factor $\eta$ & 0.999
& GH nodes $N_{\mathrm{GH}}$ & 9 \\

Monte Carlo samples & $10^5$
& Random seed & 20260901 \\
\bottomrule
\end{tabular}
\end{table}

The predicted uncertainty ellipse has major-axis standard deviation
$\sigma_{\max}$ and minor-axis standard deviation $\sigma_{\max}/5$.
Radial- and transverse-dominant configurations are obtained by exchanging
the orientations of these two principal axes. From
Table~\ref{tab:main} onward, the dominant axis is transverse and its
standard deviation is denoted by $\sigma_t=\sigma_{\max}$. The reference
SNR is that of maximum-ratio transmission (MRT),
$P_T\|\bh_b\|^2/\sigma_n^2=20$~dB, and $\rho=0.3$ unless otherwise
stated. With the point-null precoder~\eqref{eq:pointprecoder}, Bob's SNR
in~\eqref{eq:sinrbob} is 6.5~dB at $\rho=0.3$, as the null at the predicted
Eve position costs 11.9~dB of the MRT gain in this co-angular geometry.

Mean Eve SINR values are reported as
$10\log_{10}\!\left(\mathbb{E}[\gamma_e]\right)$, i.e., averaging is
performed on the linear SINR before conversion to decibels.

\begin{figure}[t]
\centering
\includegraphics[width=0.93\columnwidth]{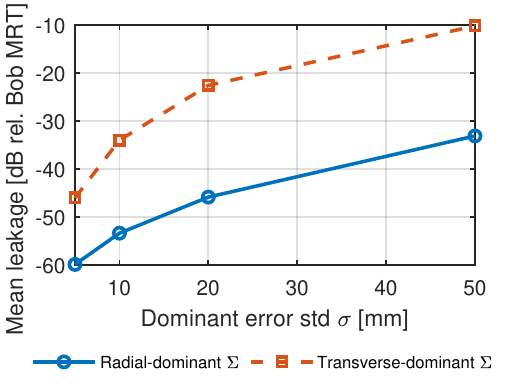}
\caption{Point-null information leakage under radial- and
transverse-dominant tracking covariance. The transverse case leaks
13.8--23.2 dB more for the same major-axis standard deviation.}
\label{fig:aniso}
\end{figure}

The first experiment isolates the geometry from the AN design. With the
information beam in~\eqref{eq:pointprecoder} alone, the mean leakage
$\mathbb{E}[|\bh^{H}(\bp)\bv|^{2}]$ is evaluated as the tracking ellipse
is changed from radial- to transverse-dominant while preserving the same
major-axis spread. As shown in Fig.~\ref{fig:aniso}, the transverse case
leaks 19.3~dB more at 10~mm and 23.2~dB more at 20~mm. A scalar
uncertainty magnitude therefore hides the directional component that
governs security degradation.

\begin{table}[t]
\centering
\caption{Eve mean SINR at $\rho=0.3$ under transverse-dominant tracking
covariance (dB). Lower is better.}
\label{tab:main}
\footnotesize
\setlength{\tabcolsep}{2.6pt}
\begin{tabular}{r@{\quad}rrrrrr}
\toprule
$\sigma_t$ [mm] &
control$^\dagger$ &
isotropic &
first-order$^\ddagger$ &
rank-one &
predictive &
gain \\
\midrule
 5 & $-27.5$ & $-27.6$ & $-33.0$ & $-33.4$ & $-33.2$ & $5.6$ \\
10 & $-15.6$ & $-15.9$ & $-21.7$ & $-21.4$ & $-21.8$ & $5.9$ \\
20 & $ -4.2$ & $ -4.7$ & $-11.7$ & $-14.6$ & $-13.5$ & $8.8$ \\
50 & $  8.2$ & $  7.2$ & $ -2.6$ & $ -5.0$ & $ -4.5$ & $11.7$ \\
\bottomrule
\end{tabular}
\vspace{1mm}
\begin{minipage}{0.96\columnwidth}\footnotesize
$^\dagger$No AN interference, with the data power held at
$(1-\rho)P_T$ to isolate the interference contribution.
$^\ddagger$Design based on $\bJ\bSig_p\bJ^H$ only.
Gain is isotropic minus predictive.
\end{minipage}
\end{table}

\begin{figure}[t]
\centering
\includegraphics[width=0.93\columnwidth]{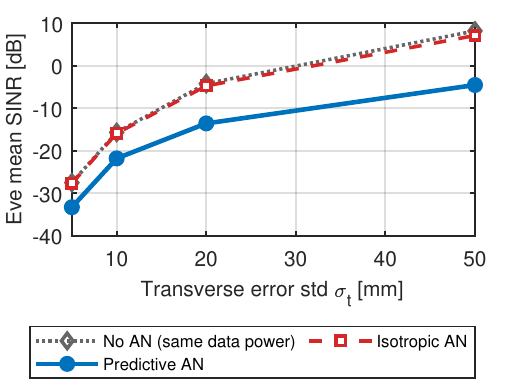}
\caption{Eve mean SINR versus transverse tracking error. Isotropic AN
remains close to the same-data-power control, whereas predictive AN
yields lower Eve mean SINR over the tested spreads.}
\label{fig:main}
\end{figure}

Table~\ref{tab:main} and Fig.~\ref{fig:main} show that allocating power
to Bob-nullspace AN is not by itself sufficient. Isotropic AN improves
on the same-data-power control by only 0.14--1.07~dB, whereas predictive
shaping lowers Eve's mean SINR by 5.6--11.7~dB relative to isotropic AN
at the same AN power. Bob's SNR is identical across the AN schemes
because both satisfy the Bob-nullspace constraint by construction.

The mean interference-to-noise ratio at Eve, $\rho P_T\,\mathbb{E}[\bh^{H}\bQ\bh]/\sigma_n^{2}$, explains the mechanism. Isotropic AN lies 8.8--16.0~dB below the noise floor and thus
barely contributes to the denominator of~\eqref{eq:sinr}, whereas
predictive shaping places the same AN power 3.9--9.7~dB above it. The
advantage in delivered AN power remains between 18.2 and 20.4~dB over
the tested spreads. Hence, the increase in Eve-SINR separation from
5.6~dB at 5~mm to 11.7~dB at 50~mm primarily reflects how much of this
AN-power advantage is masked by the receiver noise floor at smaller
tracking spreads.

\begin{figure}[t]
\centering
\includegraphics[width=0.93\columnwidth]{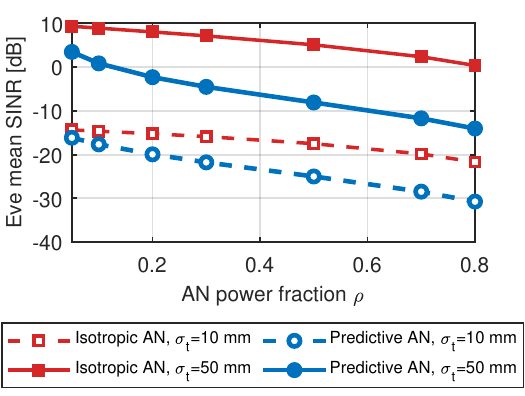}
\caption{Power-split sweep. Predictive shaping improves on isotropic AN
for every tested $\rho$, with the gap reaching 14.4 dB at $\rho=0.8$.}
\label{fig:rho}
\end{figure}

Fig.~\ref{fig:rho} shows that the advantage is not tied to the nominal
choice $\rho=0.3$. Predictive shaping outperforms isotropic AN throughout
the tested power-allocation range, and at 50~mm the gap grows from
5.9~dB at $\rho=0.05$ to 14.4~dB at $\rho=0.8$. Since both schemes
receive the same AN-power fraction at each operating point, the widening
gap shows that additional AN power is converted more effectively into
interference at Eve when it is placed in the predictive channel
subspace.

\begin{figure}[t]
\centering
\includegraphics[width=0.93\columnwidth]{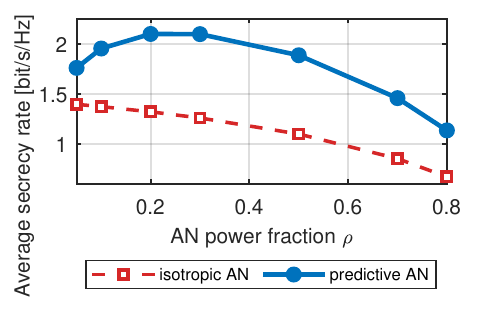}
\caption{Average secrecy rate versus AN power fraction at
$\sigma_t=50$~mm. Predictive shaping raises the peak average secrecy
rate by $0.70$~bit/s/Hz and shifts the preferred AN fraction from
$\rho=0.05$ to $\rho=0.20$.}
\label{fig:secrecy}
\end{figure}

For the same 50-mm case, Fig.~\ref{fig:secrecy} translates the Eve-SINR
advantage into the end-to-end secrecy metric, with $R_s(\bp)$
in~\eqref{eq:secrecy} evaluated for each Monte Carlo realization before
averaging. Isotropic AN reaches a maximum average secrecy rate of
1.40~bit/s/Hz at $\rho=0.05$, whereas predictive AN reaches
2.10~bit/s/Hz at $\rho=0.20$, a gain of 0.70~bit/s/Hz between the two
maxima. The largest pointwise gain is 0.84~bit/s/Hz at $\rho=0.30$.
Although the Eve-SINR separation in Fig.~\ref{fig:rho} keeps increasing up
to $\rho=0.8$, a larger $\rho$ also reduces Bob's information power through
the $(1-\rho)$ factor. Thus, the AN fraction that most strongly suppresses
Eve need not maximize the secrecy rate.

\begin{figure}[t]
\centering
\includegraphics[width=0.93\columnwidth]{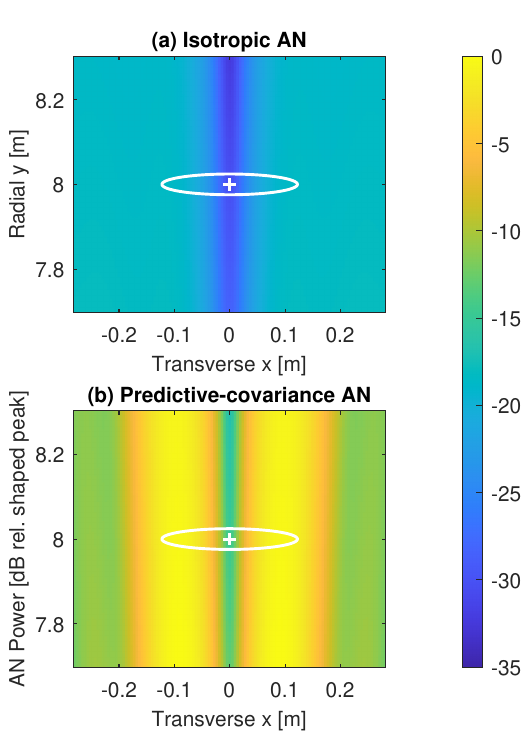}
\caption{Expected AN power around predicted Eve for $\sigma_t=50$~mm.
The white ellipse is the 95\% tracking region and the cross is its mean.
The predictive design places coherent AN in the transverse error lobes,
where the point-null information beam leaks. Both panels share one
color scale.}
\label{fig:map}
\end{figure}

Fig.~\ref{fig:map} provides the spatial interpretation. The dark line at
the predicted mean in the predictive panel is not a defect, since the
information precoder already places a null at that position. AN is
instead concentrated on either side of the mean, where transverse
motion causes information leakage, precisely the region identified by
Fig.~\ref{fig:aniso} as the most sensitive. The tracking covariance
controls the weighting and orientation of these spatial modes through
\eqref{eq:rbar} or \eqref{eq:gh}.

The Taylor approximation remains accurate over the smaller tracking
spreads. Using $\overline{\bR}_{\mathrm{GH}}$ as reference, its relative
Frobenius error is $7.4\times10^{-5}$, $1.18\times10^{-3}$, and
$1.83\times10^{-2}$ at 5, 10, and 20~mm, respectively. On the
fluctuating component
$\overline{\bR}-\bh_0\bh_0^H$ alone, the corresponding errors are
$0.9\%$, $3.7\%$, and $15\%$. Nevertheless, designing with
\eqref{eq:gh} using $N_{\mathrm{GH}}=61$ instead of
\eqref{eq:rbar} changes Eve's mean SINR by less than $0.01$~dB at
5 and 10~mm and by only $0.18$~dB at 20~mm. At 50~mm the relative
Frobenius error increases to 0.562, so the reported predictive second
moment uses the Gauss--Hermite construction. The corresponding retained
AN ranks are 2, 2, 2, and 4 at 5, 10, 20, and 50~mm, respectively,
showing that the predicted channel variation remains confined to a
low-dimensional subspace even when the local Taylor approximation is
no longer adequate.

Table~\ref{tab:main} also reports two ablations. The
first-derivative-only design based on $\bJ\bSig_p\bJ^H$ is 0.24 and
0.07~dB worse than the full predictive design at 5 and 10~mm,
respectively, and 1.80 and 1.91~dB worse at 20 and 50~mm. Thus,
first-order channel variation explains most of the predictive-AN
behavior for small tracking spreads, while the complete predictive
second moment becomes more relevant as the uncertainty region widens.
The 50-mm difference cannot be interpreted as a purely second-order
effect because the full design uses Gauss--Hermite quadrature in that
regime.

The rank-one design, which allocates all AN power to $\mathbf{u}_1$, is
better than \eqref{eq:qpc} in mean Eve SINR by 0.15~dB at 5~mm,
worse by 0.39~dB at 10~mm, and better by 1.10 and 0.46~dB at 20 and
50~mm, respectively. At 50~mm and $\rho=0.3$, it provides
0.05~bit/s/Hz more average secrecy rate but leaves $0.41\%$ of the
position-error realizations with zero secrecy, compared with only
$0.10\%$ for \eqref{eq:qpc}. We therefore interpret
\eqref{eq:qpc} as a low-rank predictive-subspace coverage rule that
trades some mean-SINR performance at larger spreads for fewer
zero-secrecy events, rather than as an optimizer of mean Eve SINR.

\subsection{Mobility and Design Staleness}

The preceding experiments keep $\bSig_p$ fixed to isolate spatial
geometry from timing effects. To verify whether the same AN-placement
mechanism persists when the design becomes stale between updates, we
also consider a tracker-in-the-loop experiment, in line with the
predictive secure-transmission settings in
\cite{ref_uav,ref_mobility}. Eve moves transversely at
$1.5$~m/s, and a constant-velocity EKF receives position measurements
with standard deviation 5~mm. The transmitter redesigns $\bv$ and
$\bQ$ every $T_{\mathrm{upd}}=20$~ms.

Each redesign uses the prediction at the midpoint of the upcoming
interval,
$\widehat{\bp}[t+T_{\mathrm{upd}}/2|t]$ and
$\bSig_p[t+T_{\mathrm{upd}}/2|t]$, which centers the spatial design on
the expected Eve position within that interval. The covariance contains
only the tracker's prediction uncertainty and does not include the
deterministic displacement accumulated around this midpoint between
successive redesigns. At $1.5$~m/s, this displacement reaches
$\pm15$~mm around the design point. After filter warm-up,
$\sigma_{\max}$ is approximately $4.4$~mm, the Taylor approximation
remains within its validated regime, and the retained AN rank is 2
throughout the observed window.

\begin{figure}[t]
\centering
\includegraphics[width=0.93\columnwidth]{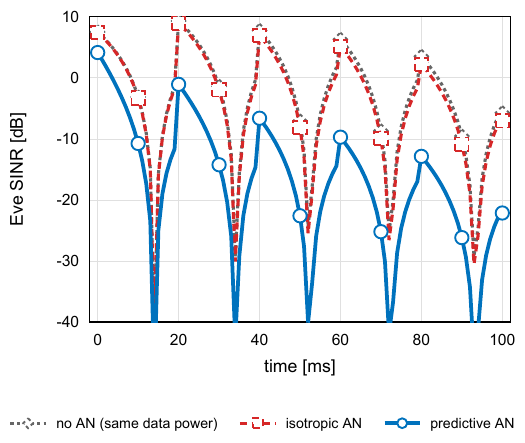}
\caption{Eve SINR over time with an EKF in the loop, redesigning every
$20$~ms. Isotropic AN remains close to the same-data-power control,
whereas predictive AN stays lower throughout the observed window.}
\label{fig:mobility}
\end{figure}

Fig.~\ref{fig:mobility} shows the expected periodic variation as the
design ages within each update interval. Averaging the dB values of the
101 one-millisecond samples over the observed window gives Eve SINRs of
$-4.82$~dB for isotropic AN and $-17.60$~dB for predictive AN, a
12.8-dB separation. Averaging the linear SINR first and converting the
result to decibels, consistently with the static experiments, gives
$0.82$ and $-8.12$~dB, respectively, corresponding to an 8.9-dB
separation. The corresponding peak Eve SINRs are $8.93$ and $4.13$~dB.

Isotropic AN improves on the same-data-power control by only
$0.88$~dB in the dB average. Moreover, the fraction of the observed
interval for which Eve's SINR remains at or below $-10$~dB is 0.22 for
isotropic AN and 0.77 for predictive AN. Since both schemes use the
same AN-power fraction, the dynamic experiment reinforces the static
results, with the main advantage coming from where the available AN power is
placed rather than from allocating power to AN alone. In this mobility
example, however, the placement is dominated by the predicted mean
position: a covariance-free variant placing all AN along
$\Pperp\bh_e$ differs from predictive AN by only $0.02$~dB in the dB
average.

\subsection{Limitations}

The study isolates geometry and tracking uncertainty using a narrowband
LoS ULA, Gaussian position errors, perfect Bob CSI, and a single Eve.
Off-diagonal terms of $\bSig_p$ are exercised through one rotated
uncertainty case: a $45^\circ$ rotation at unchanged eigenvalues yields
gains over isotropic AN of 7.1 and 11.3~dB at
$\sigma_{\max}=20$ and 50~mm, respectively, within 0.01~dB of aligned
ellipses having the same transverse standard deviation. Removing $[\bSig_p]_{12}$ from the design covariance changes these gains by
less than 0.05~dB. Hence, the
formulation accommodates correlated tracking errors, although in the
geometry considered here the transverse uncertainty component, rather
than the cross-covariance itself, mainly governs performance.

The mobility experiment uses a simple constant-velocity tracker and is
intended only to illustrate periodic redesign and design staleness; it
is not presented as an end-to-end tracking contribution. Multipath,
calibration errors, imperfect Bob CSI, non-Gaussian tracking models,
and multiple eavesdroppers require separate validation.

\section{Conclusion}
\label{sec:conclusion}

Near-field security depends on the orientation of tracking uncertainty, not
only on its magnitude.  Transporting the predictive Cartesian covariance
through the spherical-wave channel provides a compact predictive subspace for
AN placement in Bob's nullspace, using a closed-form local expansion where it
is accurate and positive-semidefinite quadrature as a numerical fallback.  For
the co-angular case studied here, predictive-covariance AN lowers Eve's mean
SINR by up to 11.7 dB and raises the peak average secrecy rate by $0.70$
bit/s/Hz relative to isotropic nullspace AN at equal AN power. The advantage
persists under periodic redesign with a tracker in the loop.

\bibliographystyle{IEEEtran}
\bibliography{references}

\end{document}